\documentclass[12pt]{iopart}
\expandafter\let\csname equation*\endcsname\relax
\expandafter\let\csname endequation*\endcsname\relax
\usepackage{amssymb}
\usepackage{amsmath}
\usepackage{amsthm}
\usepackage[numbers,sort&compress,square]{natbib}
\usepackage{bm}
\usepackage{graphicx}
\usepackage{calc}
\usepackage[dvipsnames]{xcolor}
\usepackage{hyperref}
\usepackage[capitalise]{cleveref}
\usepackage{tabularray}

\theoremstyle{definition}

\newcommand{\revision}[1]{\textcolor{black}{#1}}

\newcommand{\eexp}[1]{e^{#1}}
\newcommand{\norm}[1]{\left\lVert#1\right\rVert}

\begin{document}

\title[Chaotic Dynamics $n$-ary Markets]{Emergence of Chaos in the Dynamics of $n$-ary Option Markets with Belief and Agent Cross Talk}

\author{XinYan Li$^{1,\dagger}$, Jingjing Niu$^{1,\dagger}$, Sarah Rajtmajer$^2$ and Christopher Griffin$^{3,*}$}
\address{
	$^1$Department of Computer Science,
	The Pennsylvania State University,
    University Park, PA 16802
    }
\address{
	$^2$College of Information Sciences and Technology,
	The Pennsylvania State University,
    University Park, PA 16802
    }
\address{
	$^3$Applied Research Laboratory,
	The Pennsylvania State University,
    University Park, PA 16802
    }
\address{$^\dagger$These authors share first authorship and are listed alphabetically by surname.}
\address{$^*$Corresponding Author}

\eads{
\mailto{xfl5347@psu.edu}, 
\mailto{jpn5571@psu.edu},
\mailto{smr48@psu.edu},
\mailto{griffinch@psu.edu}}
\date{\today~-~Preprint}

\begin{abstract}
We construct a dynamic system modelling trader beliefs and asset spot prices in $n$-ary option markets. We extend existing work on binary option market models to three asset classes and show that its theoretical characteristics are similar to the binary option case in which price acts as a damper in the system. We show that for small numbers of $N$ traders, this damping can prevent the emergence of complex dynamics but for larger values of $N$, complex (potentially chaotic) dynamics emerge. In particular, numerical computation of the maximum Lyapunov exponent suggests that chaos appears in markets with at least $N = 20$ traders and, in the presence of inter-agent communication, with as few as $N = 8$ traders. We demonstrate that the market model satisfies a form of the efficient market hypothesis and use this observation to study estimation of agents' beliefs using observed prices.  This work provides insights into agent behaviours in $n>2$ option markets, of which modern prediction markets are examples.
\end{abstract}

\vspace{2pc}
\maketitle
\section{Introduction}

The recent explosion of prediction market use in the United States has led to a flurry of interest in their user makeup, growth, and dynamics \cite{akey2026wins,burgi2025makers,diercks2026kalshi,dubach2026anatomy,ng2026price,reichenbach2025exploring}. B{\"u}rgi et al. \cite{burgi2025makers} and Diercks \cite{diercks2026kalshi}  study Kalshi, the largest predict market (by valuation) in the US, and in particular consider its pricing dynamics \cite{burgi2025makers} and its use for predicting both observable and unobservable economic indicators \cite{diercks2026kalshi}. Ackey et al. \cite{akey2026wins}, Reichenbach et al. \cite{reichenbach2025exploring} and Dubach \cite{dubach2026anatomy} study PolyMarket, the largest prediction market to use blockchain technology \cite{dubach2026anatomy}. This work focuses specifically on the detailed microstructure of PolyMarket \cite{dubach2026anatomy}, the ability of this system to provide accurate predictions \cite{reichenbach2025exploring} and its highly inequitable winnings distribution \cite{akey2026wins}. Beyond these, there are several other prediction markets with widespread participation (see \cite{diercks2026kalshi,ng2026price} for recent reviews). 

Prediction markets are binary or more generally $n$-ary markets in which assets corresponding to future events (e.g., sports outcomes \cite{TZ88}, elections \cite{BFR97}) can be bought and sold. These actions cause changes to the underlying asset prices (in a manner similar to paramutual betting).  Hanson \cite{H90,H91,R97} studied these markets first. Since then there have been extensive theoretical studies, even before the current interest caused by their large-scale adoption  
\cite{WZ04,SWPG04,M06,BR03,WZ06,DJK20,CD16,CV10}. Tziralis and Tatsiopoulos provide a comprehensive survey of work in this area through 2007 \cite{TT07}. Notably, $n$-ary markets are banned in most regions because trades are (essentially) naked bets on the outcome of an event and are often the target of fraud \cite{T14}. They had been used on Wall Street during the 1800s \cite{RS04}.

Markets have been studied extensively in the econophysics literature both in theory and simulation (see e.g., \cite{M00,CS01,BVS06,SZSL07,S01,SP08,RP03,MZ08,CS01a,HP02,TFM18,D21}). Recently, Zhou et al. \cite{ZZL22} investigate information delay in market models. Dicks et al. study learning by market participants \cite{DPG24}, which is potentially relevant to modeling prediction markets, and learning is also considered by Vives, with a study on market microstructure and learning. \cite{V10}. Bornholdt considers spin systems using Potts models \cite{B22} and  Lan and Fang \cite{LF24} also consider an Ising model,  as do Krause and Bornholdt \cite{KB13}. There are also studies (see e.g., Zhang and Huang \cite{ZH10} and Cotfas \cite{C13}) that use quantum mechanical approaches to modelling for market behaviour. From this sample of the literature, it is clear there is substantial potential for major contributions to our understanding of prediction markets using principles from physics.

Binary option markets \cite{BL78} 
have been modelled previously from this perspective by Gampe and Griffin \cite{GG23} and Waldhausen and Griffin \cite{waldhausen2025binary}. In the case of an $n$-ary market (where $n \geq 2$), asset prices can be interpreted as categorical probabilities \cite{M06,WZ06}. Waldhausen and Griffin \cite{waldhausen2025binary} use this observation to interpret a binary option market as a dynamic process on the information geometric (Riemannian) manifold corresponding to a Bernoulli variable with the metric given by the Fisher information metric \cite{N20,A16} using techniques from non-Euclidean dynamics \cite{MR13}. In this paper, we extend these earlier results by considering a three-asset (trinary option) market and study price and trader asset valuation (belief) dynamics both with and without exogenous trader interaction. In the case without such interaction, only the asset prices store and convey information among the trading population. Our results are as follows:
\begin{enumerate}
    \item Consistent with the prior work of Waldhausen and Griffin \cite{waldhausen2025binary} we formulate a dynamic belief model using a Lagrangian formalism.
    \item We show for small numbers of agents that the commonly observed price acts as a damper, drawing all behaviours back to a centre manifold, even in the presence of off-market interaction.
    \item For sufficiently large numbers of agents, i.e., complex markets, we show that the market dynamics become chaotic. This transition to chaos happens for smaller markets when we allow agents to interact with each other outside the market.
    \item We propose an efficient market hypothesis for this model by showing that the market price tracks the average agent belief and test price/belief predictability using an extended Kalman filter for small market sizes. 
\end{enumerate}

The remainder of this paper is organized as follows. We state our mathematical model of market dynamics in \cref{sec:Model}. This is a generalization of earlier work by Waldhausen and Griffin \cite{waldhausen2025binary}. In \cref{sec:Theory} we provide theoretical results on the properties of this model. We then study the model numerically in \cref{sec:Experiment} showing that chaotic behaviour emerges naturally as the market size increases. An efficient market hypothesis is formulated and analysed in \cref{sec:Prediction}. In \cref{sec:Conclusion} we give conclusions and future directions.

\section{Mathematical Model}\label{sec:Model}
\subsection{Market Model}
For simplicity and in keeping with prior work \cite{waldhausen2025binary,GG23} we use a logarithmic market scoring rule (LMSR) model in which we assume there are $N$ asset classes and $q^i \geq 0$ is the number of shares of asset type $i \in \{1,\dots,N\}$ currently purchased by all traders in the market. Then the spot price of asset type $i$ is given by,
\begin{equation*}
p^i = \frac{\eexp{\beta q^i}}{\sum_k \eexp{\beta q^k}}.
\end{equation*}
Here $\beta$ is a market liquidity constant, which affects the rate of change of the spot price as a result of trader activity. We can think of $\left(p^1,\dots,p^{N-1}\right)$ as being probabilities given by a Boltzmann distribution with $p^0 = 1 - p^1 - p^2 - \cdots - p^{N-1}$ and consequently, $p^0 + \cdots p^{N-1} = 1$ and $0 \leq p^i \leq 1$ for all $i$. Thus the vector $\mathbf{p} \in \Delta_{N-1}$, where $\Delta_{N-1}$ is the $N-1$ dimensional unit simplex embedded in $\mathbb{R}^n$. Straightforward differentiation shows that,
\begin{equation*}
    \dot{p}^i = \sum_{j=0}^{N-1} \beta p^ip^j\left(\dot{q}^i - \dot{q}^j\right),
\end{equation*}
where $\dot{q}^i$ depends on the activities of agents in the market, which we define in \cref{eqn:QDot}.

Assume the market consists of $n \geq 1$ agents. Following Waldhausen and Griffin \cite{waldhausen2025binary}, suppose agent $i$ has a belief about the price of asset type $j$ denoted by $\rho^{(i),j} \in [0,1]$ and so that,
\begin{equation*}
    \bm{\rho}^{(i)} = \left\langle \rho^{(i),0},\dots,\rho^{(i),N-1}\right\rangle,
\end{equation*}
is the vector of beliefs of Agent $i$ with $i \in \{1,\dots,n\}$. As in \cite{waldhausen2025binary}, we assume agent $i$ purchases asset $j$ if $\rho^{(i), j} > p^j$ and otherwise will sell the asset so that,
\begin{equation*}
    \dot{q}^j = \sum_{i=1}^n Q^i\left(\rho^{(i),j} - p^j\right),
    \label{eqn:QDot}
\end{equation*}
where $Q^i \geq 0$ is the purchasing power of Agent $i$. The price dynamics are then,
\begin{equation*}
    \dot{p}^j = \sum_{k=0}^{N-1} \beta p^jp^k\left(\sum_{i=1}^n Q^i\left(\rho^{(i),j} - p^j\right) - \sum_{i=1}^n Q^i\left(\rho^{(i),k} - p^k\right)\right),
\end{equation*}

\subsection{Belief Model}\label{sec:BeliefModel}
To construct dynamics for agent beliefs, we use a variation on Friston's Free Energy principle, a form of the Bayesian brain hypothesis \cite{FKH06,F09,friston2010free,F12,K12,FDSH23}, following the approach in Waldhausen and Griffin \cite{waldhausen2025binary}. Friston et al. \cite{FKH06,F09,friston2010free,F12,K12,FDSH23} interpret the Bayesian brain hypothesis by assuming that the brain attempts to minimize ``surprise'' by building models consistent with observed phenomena. Ideal models minimize energy because they do not need to be updated (rewritten), which requires energy by Landauer's principle \cite{L61}. Extensive details on the underlying physics of this model can be found in \cite{waldhausen2025binary}. We summarize our geometric approach below for an arbitrary belief and then specialize this framework to the agents operating in our $N$-ary options market.

A belief is simply a probability distribution. In our case, a belief is a categorical distribution with $N$ outcomes corresponding to the $N$ assets. In the general case, we have a probability distribution $p(\mathbf{x}|\bm{\eta})$ parameterized by $\bm{\eta}$. Given a parameterized distribution, the Fisher metric is defined componentwise as,
\begin{equation*}
g_{jk}(\bm{\eta}) = \int_X \frac{\partial \log\left[p(\mathbf{x}|\bm{\eta})\right]}{\partial \eta_j}\frac{\partial \log\left[p(\mathbf{x}|\bm{\eta})\right]}{\partial \eta_k}p(\mathbf{x}|\bm{\eta})\, dx.
\end{equation*}
The kinetic energy action is then,
\begin{equation*}
    \revision{A} = \frac{1}{2} \int_{\lambda_0}^{\lambda_f}  \mathbf{g}_{jk}(\bm{\eta}) \frac{\partial\eta^j}{\partial \lambda} \frac{\partial\eta^k}{\partial \lambda} \,d\lambda,
\end{equation*}
using Einstein summation convention and gives the \revision{square distance measured in nats} along a parametrically defined path $\bm{\eta}(\lambda)$ with $\lambda \in [\lambda_0,\lambda_f]$ \cite{A16,N20}. This distance is (essentially) the irreversible entropy along the path, though earlier work refers to it (somewhat incorrectly) as free entropy\footnote{This connotation seems to originate from the Wikipedia article on the Fisher metric \url{https://en.wikipedia.org/wiki/Fisher_information_metric} and references Crooks \cite{C07}, who does not use this term, instead preferring thermodynamic divergence. As such, its origin is a mystery.} \cite{GG24,waldhausen2025binary}. This is the measure of ``surprise'' in Friston's Free Energy Principle. 

The continuous square distance is intimately related to a square projection distance \cite{N18} given by the Kullback-Leibler divergence, 
\begin{equation}
D_{KL}(p\vert q) = \int_X p(\mathbf{x}\vert\bm{\eta}) \log\left(\frac{p(\mathbf{x}\vert\bm{\eta})}{q(\mathbf{x}\vert\bm{\eta})}\right) d\mathbf{x}.
\label{eqn:DKL}
\end{equation}
The Kullback-Leibler divergence is locally consistent with the Fisher metric \cite{A10,A16,N20} with, 
\begin{equation*}
D_{KL}\left(p(\mathbf{x}\vert\bm{\eta})\vert p(\mathbf{x}\vert\bm{\eta}_0)\right) =\frac{1}{2} \mathbf{g}_{jk}(\bm{\eta}_0)\Delta\eta^j \Delta\eta^k + O(\norm{\bm{\Delta\eta}}^3).
\label{eqn:fisherkl}
\end{equation*}
Consequently, both the KL divergence and the Fisher metric measure square distance in nats. In information theoretic terms, the KL divergence gives the average number of additional bits needed to encode data that was generated with the distribution $p$ but assuming the distribution $q$. While not discussed in this paper, there are several connections between the Bayesian brain hypothesis, information geometry, nonlinear dynamics, and statistical mechanics. See \cite{F09,F10,KF11,LB13,KR15,BKMS17,BKR18,RBF18,CZCC21,AMTB22,FDSH23} for extensive details. 

Following Goehle and Griffin \cite{GG24} and Waldhausen and Griffin \cite{waldhausen2025binary}, we will use an information geometric construction to incorporate a model of belief in an $n$-ary market. As in \cite{waldhausen2025binary}, this integrates a Bayesian brain model to help explain trading behaviour. As in \cite{GG24,waldhausen2025binary}, we define the information theoretic mass-spring Lagrangian as,
\begin{equation*}
    \mathcal{L} = \frac{m}{2}\mathbf{g}_{jk}(\bm{\eta}) \dot{\eta}^j\dot{\eta}^k - \frac{k}{2}D_{KL}\left(\bm{\eta}'\vert \bm{\eta}\right),
\end{equation*}
where $\bm{\eta}'$ is origin of the information theoretic mass-spring system and here $D_{KL}\left(\bm{\eta}'\vert \bm{\eta}\right)$ is notational shorthand for \cref{eqn:DKL}, as used by Goehle \cite{}. Here, $m$ is a mass constant and $k$ is a spring constant, as usual. Goehle and Griffin show that the second order approximation of information theoretic mass-spring system with Bernoulli distribution recovers a variation of the Friedkin-Johnsen opinion model using the corresponding Hamiltonian, which is given generally by,
\begin{equation*}
    \mathcal{H} = \frac{1}{2m}g^{ij}\xi_i\xi_j + \frac{k}{2}D_{KL}(\bm{\eta}'|\bm{\eta}).
\end{equation*}
Here $\bm{\xi}$ is the vector of conjugate momenta and (as expected) the total energy is the sum of the kinetic and potential energies with,
\begin{equation*}
    T = \frac{1}{2m}g^{ij}\xi_i\xi_j \quad \text{and} \quad U = \frac{k}{2}D_{KL}(\bm{\eta}'|\bm{\eta}).
\end{equation*}
A complete discussion relating the kinetic and potential energies to entropy (surprise) and the Bayesian brain hypothesis can be found in \cite{}.

We now specialize the prior construction to the $N$-ary option market where Agent $i$'s belief about the price of asset $j$ is modelled by a categorical distribution given by a vector $\bm{\rho}$ of $N - 1$ parameters $\rho^{i,1},\dots,\rho^{i,{N-1}}$ and where $\rho^{i,0} = 1 - \rho^{i,1} - \cdots - \rho^{i,{N-1}}$. For a vector $\bm{\rho}$ (where we temporarily drop the agent index for notational ease), the Fisher metric, is given by \cite{},
\begin{equation*}
    g_{jk} = \frac{\delta_{jk}}{\rho^j} + \frac{1}{\rho_0}.
\end{equation*}
Given two categorical distribution parameter vectors, $\mathbf{p},\bm{\rho} \in \Delta_{N-1}$, the Kullback-Leibler divergence between the two corresponding categorical distributions is given by,
\begin{equation*}
    D_{KL}(\mathbf{p},\bm{\rho}) = \sum_{i=0}^{N-1} p^i\log\left(\frac{p^i}{\rho^i}\right).
\end{equation*}
It follows that the Lagrangian for agent $i$ is given by,
\begin{equation*}
    \mathcal{L}^{(i)} = \frac{m^{(i)}}{2}\left(\frac{\delta_{jk}}{\rho^{(i),j}} + \frac{1}{\rho_0}\right)\dot{\rho}^{(i),j}\dot{\rho}^{(i),k} - \frac{k^{(i)}}{2}D_{KL}\left(\mathbf{p},\bm{\rho}^{(i)}\right),
\end{equation*}
using Einstein summation and the complete system Lagrangian is simply,
\begin{equation*}
    \mathcal{L} = \sum_{i=1}^n \mathcal{L}^{(i)}.
\end{equation*}
Note $k^{(i)}$ is a spring constant for agent $i$, not to be confused with an index. The metric inverse is,
\begin{equation*}
    g^{jk} = \rho^j\left[\delta^{jk}(1-\rho^k) - (1-\delta^{jk})\rho^k\right],
\end{equation*}
where $\delta^{jk}$ is an appropriate Kronecker delta. From this we can read the Hamiltonian formulation,
\begin{equation*}
    \mathcal{H} = \sum_{i=1}^n \frac{1}{2m^{(i)}} \left(\rho^{(i),j}\left[\delta^{jk}(1-\rho^{(i),k}) - (1-\delta^{jk})\rho^{(i),k}\right]\right)\gamma^{(i)}_j\gamma^{(i)}_k+\frac{k^{(i)}}{2}D_{KL}\left(\mathbf{p},\bm{\rho}^{(i)}\right),
\end{equation*}
where,
\begin{equation*}
    \gamma^{(i)}_j = \frac{\partial \mathcal{L}}{\partial \dot{q}^{(i),j}},
\end{equation*}
is the conjugate momentum for $\dot{q}^{(i),j}$. From this,
\begin{equation*}
    \frac{\partial\mathcal{H}}{\partial \gamma^{(i)}_j} = \frac{1}{m^{(i)}}\left[\rho^{(i),j}\left(\delta^{jk}\left(1-\rho^{(i),k}\right) - (1-\delta^{jk})\rho^{(i),k}\right)\right]\gamma_k^{(i)}.
\end{equation*}
Likewise,
\begin{equation*}
    \frac{\partial \mathcal{H}}{\partial \rho^{(i),j}} = \frac{1}{2m^{(i)}}\left[ \delta^{jk}\left(1-2\rho^{(i),k}\right) - 2(1-\delta^{jk})\rho^{(i),k}\right]\gamma^{(i)}_j\gamma^{(i)}_k + \frac{k^{(i)}}{2}\left(\frac{p^0}{\rho^{(i),0}} - \frac{p^{j}}{\rho^{(i),j}}\right),
\end{equation*}
where (again) $p^0 = 1- p^1 - p^2 - \cdots - p^{N-1}$ and $\rho^{(i),0} = 1 - \rho^{(i),1} - \cdots - \rho^{(i),N-1}$. Then the quasi-Hamiltonian system describing market evolution is the system of $(2n+1)(N-1)$ equations given by,
\begin{align*}
&\forall i, j\left\{
    \begin{aligned}
        &\dot{\rho}^{(i),j} = \frac{\partial\mathcal{H}}{\partial \gamma^{(i)}_j} = \frac{1}{m^{(i)}}\left[\rho^{(i),j}\left(\delta^{jk}\left(1-\rho^{(i),k}\right) - (1-\delta^{jk})\rho^{(i),k}\right)\right]\gamma_k^{(i)}.\\
        &\dot{\gamma}^{(i)}_j = -\frac{\partial \mathcal{H}}{\partial \rho^{(i),j}} = -\frac{1}{2m^{(i)}}\left[ \delta^{jk}\left(1-2\rho^{(i),k}\right) - 2(1-\delta^{jk})\rho^{(i),k}\right]\gamma^{(i)}_j\gamma^{(i)}_k +\\
        &\hspace*{25em} \frac{k^{(i)}}{2}\left( \frac{p^{j}}{\rho^{(i),j}} - \frac{p^0}{\rho^{(i),0}}\right)
    \end{aligned}
\right.\\
&\forall j \left\{\dot{p}^j = \sum_{k=0}^{N-1} \beta p^jp^k\left(\sum_{i=1}^n Q^{(i)}\left(\rho^{(i),j} - p^j\right) - \sum_{i=1}^n Q^{(i)}\left(\rho^{(i),k} - p^k\right)\right)\right.
\end{align*}
From this it is immediately clear that when $\gamma^{(i),k} = 0$ and $\rho^{(i),j} = \bar{p}^j$ for all $i$ and $j$, where $\bar{p}^j$ is a fixed value, then the right-hand-side of the dynamics is zero and we have a fixed point. This is the case when all market agents agree on a set of asset prices. Furthermore, these fixed points must lie on a slow manifold (i.e., the system Jacobian evaluated at the point must have a zero eigenvalue) because transformation of $\bar{p}^j \to \bar{p}^j + \epsilon$ is still a fixed point. As we discuss in  \cref{sec:Theory} for the case when $N = 3$, we expect all such fixed points to have non-trivial centre manifolds generated by the Hamiltonian dynamics modelling agent beliefs, when $n > 1$. This is consistent with results for the case $N = 2$ (the binary option case) discussed in depth by Waldhausen and Griffin \cite{waldhausen2025binary}.

\section{Theoretical Results for Three-Asset Markets}\label{sec:Theory}

We now consider the three-asset case of the general market dynamics. Following an approach similar to Waldhausen and Griffin \citep{waldhausen2025binary}, we examine the equilibria and local stability of systems with both one and two agents and then appeal to a numerical analysis for more complex systems.

\subsection{Single Agent Case} 
\begin{figure}[!htbp]
        \centering
        \includegraphics[width=0.8\linewidth]{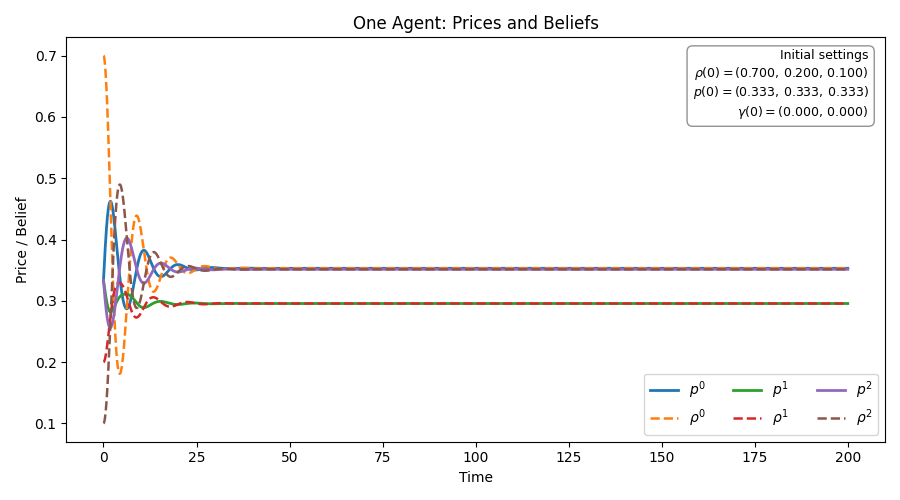}
        
        \caption{Price and belief dynamics in a single agent, three option market showing asymptotic convergence to a fixed point. The dashed lines represent the agent's beliefs with initial condition $\rho^{(i)}(0)=(0.700,0.200,0.100)$ for $i \in \{0,1,2\}$. The solid lines represent market prices $p(i)=(1/3,1/3,1/3)$ for $i \in \{0,1,2\}$.}
        \label{fig:SingleAgent}
\end{figure}

For simplicity in this case, we denote $\rho^{(1),j} = \rho^j$ and $\gamma^{(1),j} = \gamma^j$ for simplicity. Likewise, we will not adorn any parameters with an agent index. Here, $j \in \{0,1,2\}$, since we are in the three-asset case. As noted, there is an infinite collection of fixed points all with form,
\begin{equation*}
    \rho^{j} = \overline{p}^j \quad \gamma^j = 0,
\end{equation*}
where $\overline{p}^j$ is a fixed price for asset $j$. Consider the symmetric case when $\bar{p}^j = \tfrac{1}{3}$ for $j \in \{0,1,2\}$. The system Jacobian evaluated at this fixed point has eigenvalues,
\begin{align*}
    &\lambda_{1,2} = 0,\\
    &\lambda_{3,4} = \frac{-\beta m Q-\sqrt{\beta ^2 m^2 Q^2-18 k m}}{6 m}\\
    &\lambda_{5,6} = \frac{-\beta  Q+\sqrt{\beta ^2 m^2 Q^2-18 k m}}{6 m}.
\end{align*}
The eigenvalues $\lambda_{1,2}$ indicate a slow manifold caused by the continuum of fixed points. The other two eigenvalues show that this fixed point has a non-trivial stable manifold and for large enough $k$, we will have non-trivial oscillations. However, global convergence to this fixed point is not guaranteed because of the slow manifold. This qualitative behaviour is replicated across all interior fixed points (i.e., points at which $\bar{p}^j \in (0,1)$ for $j \in \{0,1,2\}$. To see this, note that at a general fixed point, the characteristic polynomial of the Jacobian matrix has form,
\begin{equation}
    \chi(\lambda) = \frac{\lambda^2}{4m^2}R(\lambda),
\end{equation}
where 
\begin{equation*}
R(\lambda) = \sum_{l=0}^4 a_l\lambda^l
\end{equation*}
is a fourth-order polynomial. Thus we see immediately each fixed point has two zero eigenvalues. The coefficients of $R(\lambda)$ are,
\begin{align*}
a_0 &= k^2,\\
a_1 &= 4 \beta  k m Q (\bar{p}^0\bar{p}^1+\bar{p}^0\bar{p}^2+\bar{p}^1 \bar{p}^2),\\
a_2 &= 4 m \left(k+3 \beta ^2 m \bar{p}^1 \bar{p}^2 \bar{p}^0 Q^2\right),\\
a_3 &= 8 \beta  m^2 Q (\bar{p}^0\bar{p}^1+\bar{p}^0\bar{p}^2+\bar{p}^1 \bar{p}^2),\quad \text{and}\\
a_4 &=   4 m^2.
\end{align*}
The fact that all parameters are positive and $\bar{p}^j \in (0,1)$ for all $j \in \{0,1,2\}$ makes it clear that all the coefficients of $R(\lambda)$ are positive (i.e., share sign). Furthermore, direct computation shows that,
\begin{align*}
    &a_3a_2-a_4a_1 =  16 \beta  m^3 Q (\bar{p}^0\bar{p}^1+\bar{p}^0\bar{p}^2+\bar{p}^1 \bar{p}^2) \left(k+6 \beta ^2 m \bar{p}^1 \bar{p}^2 \bar{p}^0 Q^2\right) > 0 \quad \text{and}\\
    & a_3a_2a_1 - a_4a_1^2 - a_3^2a_0 = 
384 \beta ^4 k m^5 \bar{p}^1 \bar{p}^2 \bar{p}^0 Q^4 (\bar{p}^0\bar{p}^1+\bar{p}^0\bar{p}^2+\bar{p}^1 \bar{p}^2)^2 > 0.
\end{align*}
Thus, $a_3a_2a_1 - a_4a_1^2 - a_3^2a_0$ shares the sign of the coefficients and by the Routh-Hurwitz stability criterion \cite{}, we see all interior fixed points must have a non-trivial stable manifold and thus all interior fixed points are neutrally stable (because of their slow manifold). This result is consistent with, but generalizes the result in \cite{waldhausen2025binary}; the price acts as a damper on the oscillations of a single agent. Unlike the dynamics in \cite{waldhausen2025binary}, however, point of convergence may not be the starting price as a result of the extra degrees of freedom allowed by the additional asset prices. This is illustrated in \cref{fig:SingleAgent}. 

\subsection{Two or More Agents}
Assume a market with $n$ agents that are all identical so that $m^{(i)} = m$, $k^{(i)} = k$ and $Q^{(i)} = Q$ for all agents. We assume the equilibrium,
\begin{equation}
    \bm{\rho}^{(i)}=\mathbf{p}=\left\langle\bar{p}^1,\bar{p}^2\right\rangle, \quad \text{and} \quad \bm{\gamma}^{(i)}=\left\langle{0,0}\right\rangle,
    \label{eq:two-agent-equilibrium}
\end{equation}
for all $i$ and denote $\bar{p}^0 = 1 - \bar{p}^1 - \bar{p}^2$ as usual. The characteristic equation of the system Jacobian matrix evaluated at this equilibrium is given by,
\begin{equation}
\chi(\lambda) = \frac{1}{4^n}\frac{1}{m^{2n}}\lambda^2\left(k+2m\lambda^2\right)^{2(n-1)}R(\lambda),
    \label{eq:two-agent-characteristic}
\end{equation}
where,
\begin{equation*}
    R(\lambda) = k^2 + 4 \beta  k m n \xi  Q \lambda + 4 m \left(k+3 \beta ^2 \eta  m n^2 Q^2\right)\lambda^2 + 8 \beta  m^2 n \xi  Q \lambda^3 + 4 m^2\lambda^4,
\end{equation*}
with,
\begin{align*}
    &\xi = \bar{p}^0\bar{p}^1 + \bar{p}^0\bar{p}^2 + \bar{p}^1\bar{p}^2\\
    &\eta = \bar{p}^0\bar{p}^1\bar{p}^2.
\end{align*}
A bit of algebra shows that this is valid for $n=1$ and recovers our result from the previous section.

\begin{figure}[!htbp]
    \centering
    \includegraphics[width=\linewidth]{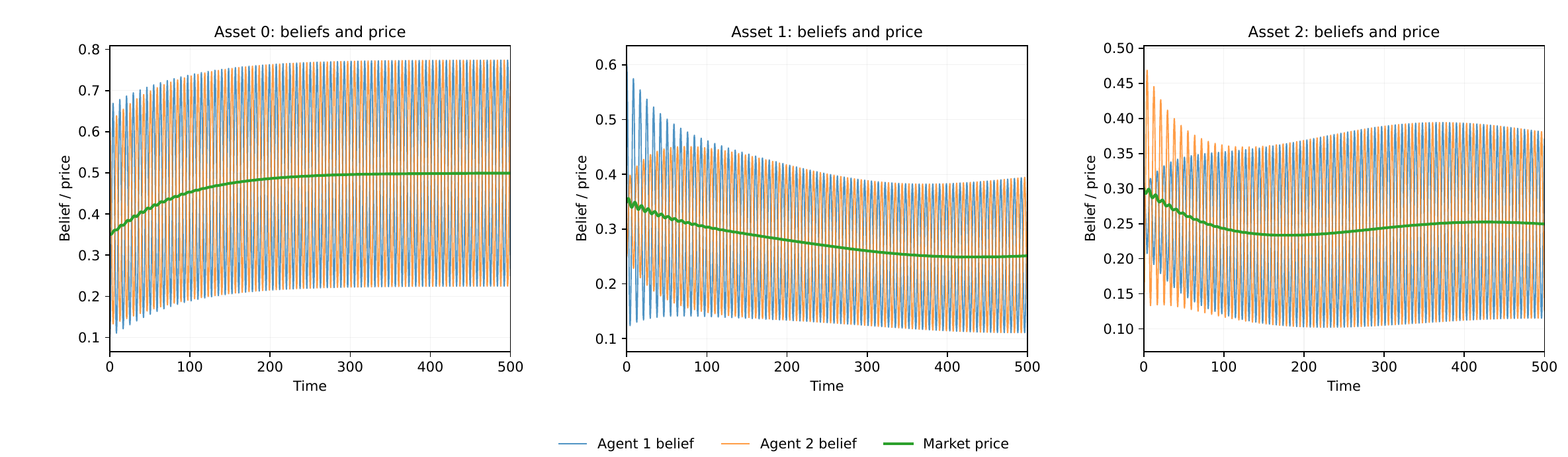}
    \caption{Belief and price dynamics for two identical agents in a three-asset market. The initial beliefs are $\rho^{(1)}(0)=(0.10,0.60,0.30)$ and $\rho^{(2)}(0)=(0.62,0.25,0.13)$, with $p(0)=(0.35,0.35,0.30)$. We use $m_i=k_i=Q_i=1$, $\beta=0.1$, and zero initial momenta.}
    \label{fig:two-agent-no-peer}
\end{figure}

Thus, the system has two zero eigenvalues, corresponding to the slow manifold we observed in the case of $n=1$. The factor,
\begin{equation}
    k+2m\lambda^2=0
\end{equation}
gives $2(n-1)$ copies of the eigenvalue,
\begin{equation}
    \lambda=\pm i\sqrt{\frac{k}{2m}}.
    \label{eq:two-agent-imaginary-mode}
\end{equation}
These purely imaginary eigenvalues are the result of the centre manifold generated by the Hamiltonian dynamics embedded in the system and suggest oscillations are possible. The remaining eigenvalues are the result of solving $R(\lambda) = 0$. Again we see,
\begin{align*}
    &a_3a_2-a_4a_1 =   16 \beta  m^3 n \xi  Q \left(k+6 \beta ^2 \eta  m n^2 Q^2\right) > 0 \quad \text{and}\\
    & a_3a_2a_1 - a_4a_1^2 - a_3^2a_0 = 384 \beta ^4 \eta  k m^5 n^4 \xi ^2 Q^4 > 0,
\end{align*}
showing the Routh–Hurwitz conditions are satisfied, and the remaining eigenvalues have negative real part. Thus, we expect to see trajectories converging to a centre manifold. This is illustrated in \cref{fig:two-agent-no-peer} in the case of two agents and in \cref{fig:placeholder} (left) for a market with of twenty agents.
Interestingly, \cref{fig:two-agent-no-peer} shows price oscillation rather than convergence in a two agent market. This was not observed in \cite{waldhausen2025binary} and suggests that the addition of the third asset class alters the complexity of the underlying dynamics in meaningful ways. We address this question more completely using numerical experiments.

\section{Experimental Results with Exogenous Agent Interaction}\label{sec:Experiment}

The preceding results generalize previous work in \cite{waldhausen2025binary}, showing that a common price creates a damping effect on the dynamics by driving the system to a stable centre manifold where belief oscillation can occur. Simultaneously, Goehle and Griffin \cite{GG24} showed (numerically) that without a common price, but with direct belief exchange, belief dynamics can exhibit chaos. Incorporating direct agent interaction and belief exchange models the fact that individuals in a market need not be motivated by the price alone. Exogenous information (especially from other traders) may affect belief. To incorporate belief sharing, essentially a form of peer pressure, we modify the Hamiltonian to include these interaction effects as,
\begin{equation}
H = \sum_{i=1}^{N} \left\{
\frac{1}{2m^{(i)}}g^{jk}\gamma_j^{(i)}\gamma_k^{(i)}
+ \frac{k^{(i)}}{2}D_{KL}\!\left(\mathbf{p},\bm{\rho}^{(i)}\right)
+ \sum_{j \neq i}^{N} k^{(i,j)}D_{KL}\!\left(\bm{\rho}^{(j)},\bm{\rho}^{(i)}\right)
\right\}.
\end{equation}
Here $k^{(i,j)}$ is the spring constant associated between Agent $i$ and Agent $j$, which, we assume, is symmetric. A variation on this model was studied in \cite{waldhausen2025binary}, where $k^{(i,j)}$ was defined using a scale-free network in a binary option market. In this setting, Waldhausen and Griffin found that even with agent interaction chaos did not appear to emerge in the dynamics; however, there was sensitivity to the initial conditions. That is, the common price seemed to create a sufficient amount of damping. 

\subsection{Twenty Agent, Three Asset Case}

In our numerical experimentation we instead consider complete population mixing (i.e., we used a complete graph structure to define $k^{(i,j)}$). 

\begin{figure}[!htbp]
        \centering
        \includegraphics[width=0.95\textwidth]{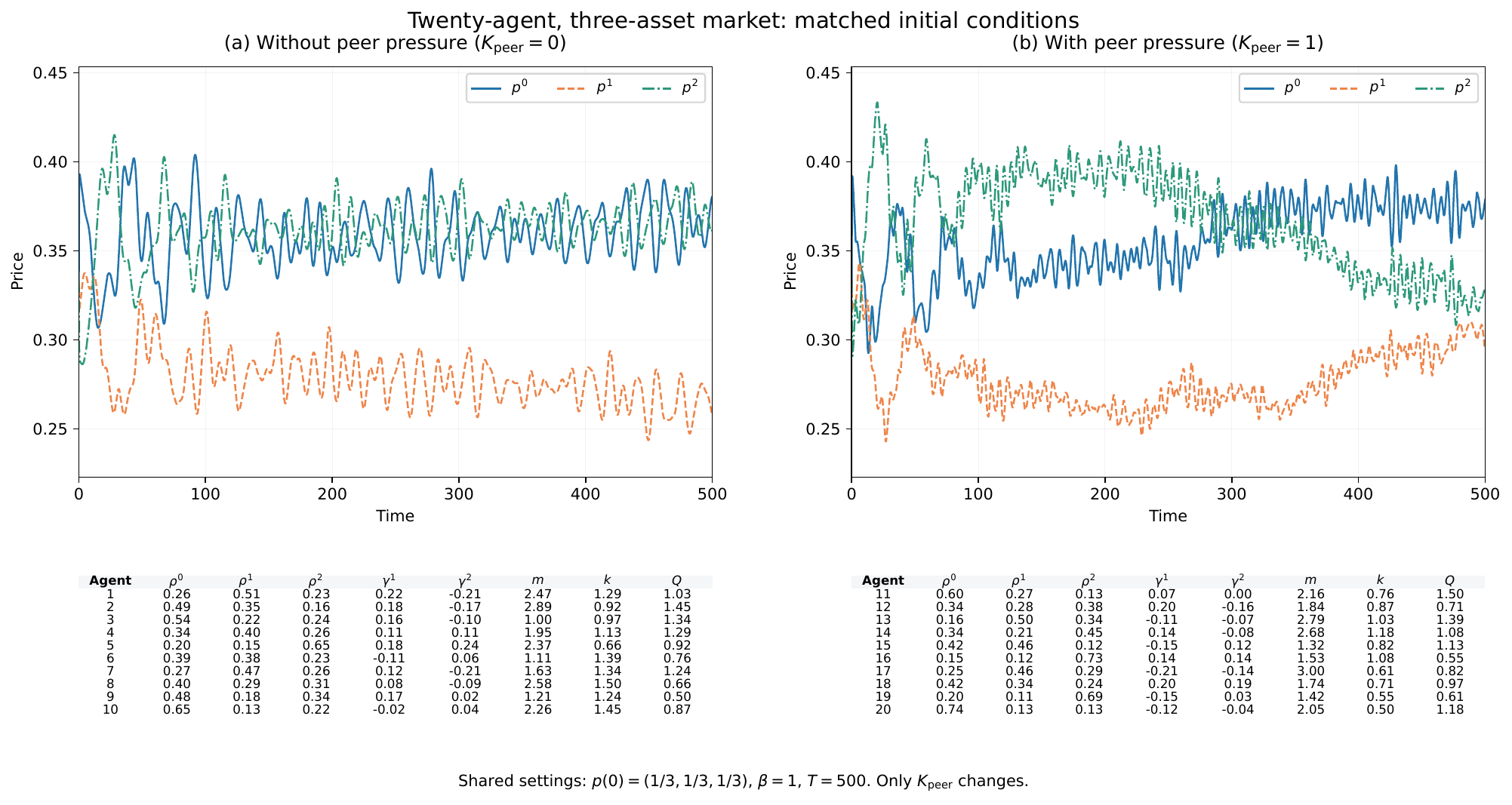}
        \caption{Example price trajectories are shown in markets with no exogenous agent interaction (left) and with exogenous agent interaction (right). Notice the increase frequency of price oscillation as a result of exogenous interactions.}
        \label{fig:placeholder}
\end{figure}

The introduction of agent interaction (peer pressure) has an immediate effect on the price dynamics as shown in \cref{fig:placeholder}.  \cref{fig:placeholder} (left) shows the price dynamics in a market with twenty agents and no interaction. That is, these agents interact only through the price. In contrast, \cref{fig:placeholder} (right) shows the price dynamics when interactions are included. The price dynamics appear more complex, with increased oscillation frequencies. As in the binary option market analysed by Waldhausen and Griffin \cite{waldhausen2025binary}, the shared market price can damp some oscillation modes without necessarily damping all belief oscillations.

\subsection{Lyapunov Exponents Results}

\begin{figure}[!htbp]
    \centering
    \includegraphics[width=0.8\linewidth]
    {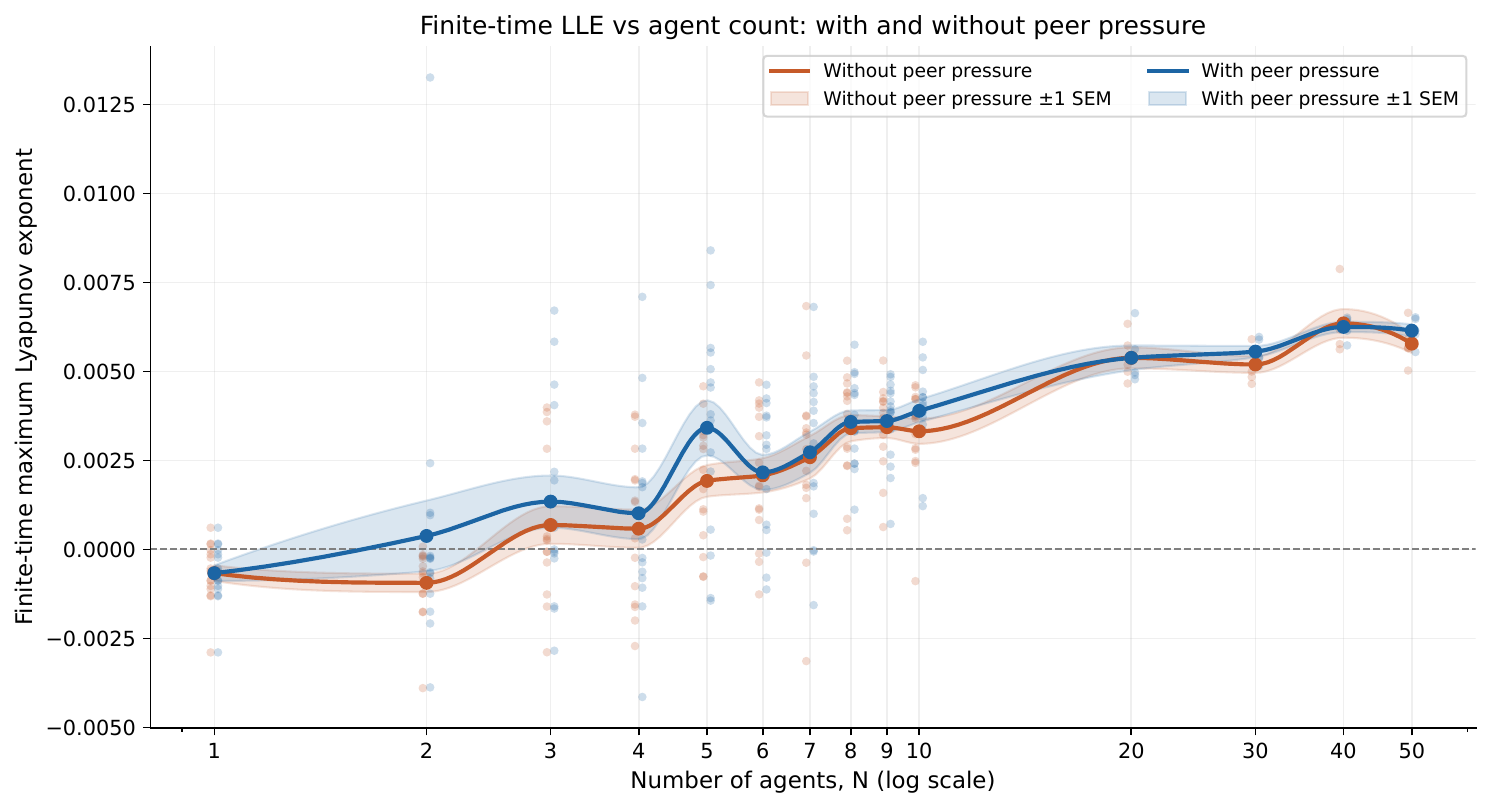}
    \caption{Finite-time Maximum Lyapunov Exponents
    with and without exogenous agent interaction. The curves show the mean finite-time Lyapunov exponents, with shaded bands indicating the standard error of the mean (SEM). For each condition, 15 seeds were used for $N=1,\ldots,10$ and five seeds for $N=20,30,40,50$, with matching seeds between the two conditions.}
    \label{fig:lle-comparison}
\end{figure}

To test this hypothesis and to determine whether these systems could exhibit chaotic behaviour (in contrast to the results in \cite{waldhausen2025binary}),  we computed finite-time maximum Lyapunov exponents for varying numbers of agents and initial conditions and for dynamics both with and without exogenous agent interactions. In these numerical experiments, agent masses $m^{(i)}$ and price coupling strengths, i.e., the spring constants $k^{(i)}$ were independently uniformly sampled in $\left[\tfrac{1}{2},10\right]$, while $Q^{(i)}$ was set to $1$ for all agents. We set $\beta = 1$ in all runs. Initial beliefs were sampled from a Dirichlet distribution with parameters $(20,20,20)$, while initial momenta were always set to zero. We used a transient period of 100 time units, followed by 500 time units of Lyapunov exponent estimation with periodic perturbation renormalization at intervals of 1 time unit. For each condition, 15 seeds were used for $N=1,\ldots,10$ and five seeds for $N=20,30,40,50$, with matching seeds between the two conditions. The numerical experiments were performed in Python using NumPy and SciPy \citep{harris2020numpy,virtanen2020scipy}. All figures in this paper were generated using Matplotlib \citep{hunter2007matplotlib}. A summary of results is shown in \cref{fig:lle-comparison}.

Without external agent interactions, the maximum Lyapunov exponent remains positive from all starting conditions at $n = 20$ agents. While this is not definitive numerical proof of chaotic dynamics because we cannot ensure that the momentum trajectories remain in a compact subset, it is highly suggestive that markets with three assets can exhibit chaotic behaviour. Moreover, positive finite-time Lyapunov exponents generally appeared at larger values of $N$. This suggests that interactions through the market price alone can produce complex dynamics in sufficiently large systems. Specifically, including external agent interactions, we find that the maximum Lyapunov exponent becomes positive from all tested starting conditions when the market contains only 8 agents. This suggests that direct interactions between agents can increase the sensitivity of the system to initial conditions and the complexity of the resulting dynamics, consistent with the 20-agent case shown in \cref{fig:placeholder}. In both cases, the data suggest that observation of the common price is not sufficient to damp the underlying chaotic dynamics as long as a sufficient number of agents participate in the market.

\section{The Efficient Market Hypothesis and Price Prediction} \label{sec:Prediction}
We conclude our analysis by advancing a form of the efficient market hypothesis for our market model. For simplicity, consider the binary option market, which allows us to represent the market price and each agent's belief using a single variable $\rho_i$ with corresponding momentum $\gamma_i$ and also assume agents do not communicate except through the market price. However, we assume agents may respond to external information that comes entirely from outside the market and its participants. We investigate how hidden beliefs may be inferred from observed prices. In this case, the price dynamics are given by,
\begin{equation*}
    \dot{p} = \beta p(1-p)\sum_{i=1}^{N} Q_i(\rho_i-p).
\end{equation*}
%
%
Let,
\begin{equation*}
    Q_{\Sigma}=\sum_{i=1}^{N}Q_i
\end{equation*}
and define the purchasing-power-weighted mean belief as,
\begin{equation*}
    \bar{\rho}_{Q} = \frac{\sum_{i=1}^{N}Q_i\rho_i}{Q_{\Sigma}}.
\end{equation*}
Then the price equation can be written as
\begin{equation}
    \dot{p} = \beta Q_{\Sigma}p(1-p)\left(\bar{\rho}_{Q}-p\right).
    \label{eq:weighted_mean_price}
\end{equation}
Notice the resulting weighted-average identity, also hold when direct belief interactions are present, provided the price dynamics remain unchanged.

This construction shows that the price adjusts toward the purchasing-power-weighted average belief of the traders at each instant. This implies a form of belief aggregation through the common market price, consistent with an information-aggregation interpretation of market efficiency. The price incorporates the mean market participant's belief, which (in turn) can be shaped by any form of information (including the price itself). We also note that from \cref{eq:weighted_mean_price} we see that that a single price may not be enough to recover every individual belief, but it does contain information about the aggregate belief. For $p\in(0,1)$,
\begin{equation}
    \bar{\rho}_{Q} = p+\frac{\dot{p}}{\beta Q_{\Sigma}p(1-p)}.
    \label{eq:mean_belief_reconstruction}
\end{equation}
Therefore, in a noise-free model, the weighted mean belief can be recovered from the price path if all model parameters are known. However, we note that information is not reflected in price immediately. Suppose the system starts at an equilibrium with
\[p=\rho_i=\eta_i=s,
\qquad
\gamma_i=0,\]
and trader $j$ receives a small information shock at time $t_s$. If $\tau=t-t_s$, then for small $\tau$,
\begin{equation}
    \gamma_j = O(\tau),
    \qquad
    \rho_j-s = O(\tau^2),
    \qquad
    p-s = O(\tau^3).
\end{equation}
Thus, the information first affects the hidden trader dynamics, then the belief, and finally the observable market price. This creates a short delay between the arrival of information and its appearance in the price.

In real data, directly using equation~\eqref{eq:mean_belief_reconstruction} may be difficult because price observations may be noisy (as a result of other exogenous noise sources) and estimating $\dot{p}$ can increase that noise. One possible approach is to treat beliefs and momenta as hidden states and estimate them from price observations using a nonlinear filter. We use an extended Kalman filter \cite{ribeiro2004kalman} to illustrate this. If a state estimate is available, the same model can also be used for short-term price prediction. For example,
\begin{equation}
    \hat{p}(t+\Delta t)\approx p(t)+\Delta t\,\beta Q_{\Sigma}p(t)(1-p(t))
    \left(\widehat{\bar{\rho}}_{Q}(t)-p(t)\right).
\end{equation}

To illustrate this approach, we consider a simulated one-agent, two-outcome market subject to an external information shock. We represent the system using the augmented state $x=(p,\rho,\gamma,\eta)^\top$, where $p$ is the market price, $\rho$ is the agent's hidden belief, $\gamma$ is the corresponding momentum, and $\eta$ represents an external information signal.

The underlying dynamics are given by
\begin{align}
\dot{p} &=
    \beta Qp(1-p)(\rho-p),\\
\dot{\rho} &=
    \frac{\rho(1-\rho)}{m}\gamma,\\
\dot{\gamma} &=
    \frac{k(p-\rho)}{2\rho(1-\rho)}+\frac{r_{\mathrm{ext}}(\eta-\rho)} {2\rho(1-\rho)}-\frac{(2\rho-1)\gamma^2}{m},
\end{align}
where $r_{\mathrm{ext}}$ controls the strength of the external information effect.

We assume that only noisy market prices are observable,
\begin{equation}
    y_j=p(t_j)+v_j,\qquad
    v_j\sim\mathcal{N}(0,R).
\end{equation}
The hidden belief, momentum, and external information signal are estimated using an augmented-state extended Kalman filter (EKF).

The EKF propagates the state estimate according to the nonlinear dynamics above, together with
$\dot{\eta}=0$ between observations. Its covariance evolves as,
\begin{equation}
    \dot{P}=AP+PA^\top+Q_c,
    \qquad A=\frac{\partial f}{\partial x},
\end{equation}
where $Q_c$ is the process-noise covariance intensity. At each observation, the estimate is updated using
\begin{align}
    K_j &=P_j^- C^\top(CP_j^-C^\top+R)^{-1},\\
    \hat{x}_j^+ &=
    \hat{x}_j^-+K_j(y_j-C\hat{x}_j^-),
\end{align}
where $C=(1,0,0,0)$ is the observation matrix.

For the numerical experiment, we set $m=k=Q=r_{\mathrm{ext}}=1$ and $\beta=0.5$. Initially, $p(0)=\rho(0)=\eta(0)=0.45$ and $\gamma(0)=0$. At $t=5$, the external information signal changes from $0.45$ to $0.70$. Noisy price observations are generated every $0.1$ time units with a noise standard deviation of $0.01$.

\begin{figure}[!htbp]
    \centering
    \includegraphics[width=0.8\linewidth]
    {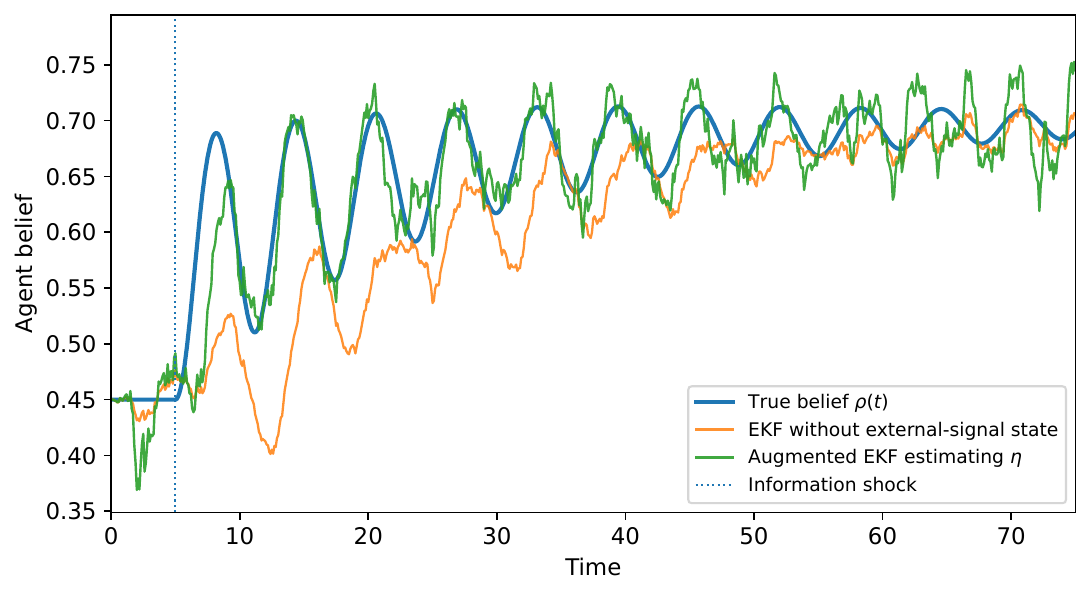}
    \caption{Hidden belief estimation using an extended Kalman filter (EKF).}
    \label{fig:hidden-belief-ekf}
\end{figure}

The filter is not informed of the timing or magnitude of the information shock. Instead, process uncertainty in the external information state allows the EKF to adapt to changes in the observations. The resulting hidden-belief estimates are shown in \cref{fig:hidden-belief-ekf}.

Using the filtered price and belief estimates, we construct short-term forecasts from the first-order price prediction equation above. The persistence baseline instead assumes that the filtered price remains unchanged over the forecast horizon. Forecast accuracy is measured by the root mean square error (RMSE) against the simulated true price, using the same forecast origins for both methods.

\begin{figure}[!htbp]
    \centering
    \includegraphics[width=0.8\linewidth]
    {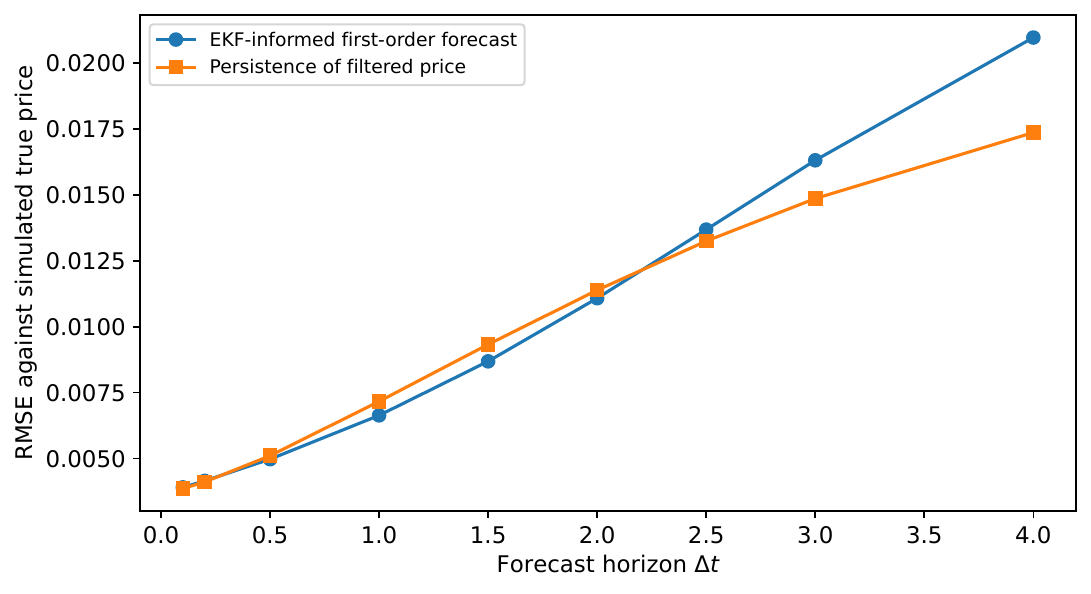}
    \caption{Short-term price prediction in a simulated two-outcome market. The model-based forecast is compared with a persistence baseline using RMSE at different prediction horizons.}
    \label{fig:ekf-price-forecast}
\end{figure}

\cref{fig:ekf-price-forecast} compares our model-based prediction with a persistence baseline, which assumes that the price remains unchanged. At $\Delta t=1$, the model gives an RMSE of $0.00664$, compared with $0.00717$ for persistence. However, the model does not perform better at every prediction horizon. These results are based on simulated data, and testing the model on real market data remains for future work.

\section{Conclusions and Future Directions}\label{sec:Conclusion}
In this paper, we extended prior results from Waldhausen and Griffin \cite{waldhausen2025binary} and Goehle and Griffin \cite{GG24} and Gampe and Griffin \cite{GG23} on modelling $n$-ary option markets. We showed that the results from \cite{waldhausen2025binary} generalize from the model of a binary option market to that of a $3$ asset (trinary) option market using a qualitatively similar argument. This suggests that all models of this class (i.e., for any value of $n$) will exhibit similar behaviour. That is, price will act as a damper on oscillations driving trajectories to a stable centre manifold. However, unlike the results in \cite{waldhausen2025binary}, we found that the dynamics in the model of the trinary option market exhibit not only sensitivity to initial conditions but also have a positive, numerically computed, maximum Lyapunov exponent. While not conclusive because the dynamics do not necessarily evolve on a compact manifold, this is highly suggestive that the addition of the third asset creates conditions for chaotic dynamics to emerge. In addition to this, we formulated (and demonstrated) that this model satisfies a form of efficient market hypothesis and investigated the possibility of back-inferring agent beliefs using the revealed spot price of the asset.

A major area of future research would be to compare this model with data from real prediction markets. In the current work, the agent parameters and initial states are known (and randomly chosen). With real market data, these quantities would need to be estimated from observed prices and trading activity. Additionally, agent beliefs seem to exhibit substantial whip because the underlying spring model is only damped by the common price. It may be necessary to introduce an additional damping factor (as discussed in \cite{GG23}) as part of future work in fitting real-world data. Finally, investigating how new information enters the market would be of interest. As noted, changes in an agent belief may affect the price only after some delay and in a way that is mediated by the liquidity constant $\beta$ (see \cite{waldhausen2025binary}). This raises questions about how quickly such a change can be detected from price data and what information about the original change can be recovered.

\section*{Acknowledgements} XYL, JN, SR and CG were supported in whole or part by the National Science Foundation Grant \#2537350. CG would like to thank Sean Golder for pointing out the inconsistency in the use of the term ``free entropy'' that is noted in \cref{sec:BeliefModel}.

\section*{AI Disclosure} The text of this paper was prepared without the use of artificial intelligence. The Python code used for numerical experimentation was partially generated with the help of artificial intelligence, then reviewed and verified. A second Mathematica codebase was developed by hand and trajectories were compared to ensure the Python implementation was correct.

\bibliographystyle{iopart-num}
\bibliography{main}
\end{document}